\documentclass{cpbtex}
\usepackage{graphicx}
\usepackage{caption}
\usepackage[protrusion=false]{microtype}

\renewcommand{\thesection}{\arabic{section}}

\makeatletter
\renewcommand{\@seccntformat}[1]{\csname the#1\endcsname.\enspace}
\makeatother

\newcommand{\rr}[1]{\left\langle #1\right\rangle}
\newcommand{\ii}{\mathrm{i}}

\begin{document}
\begin{CJK*}{UTF8}{gbsn}

\title{Dynamical transitions between scattering and bound states of magnons driven by complex interactions}
\author{Kun-Liang Zhang$^{1}$\thanks{Corresponding author. E-mail: \href{mailto:zhangkl@fosu.edu.cn}{zhangkl@fosu.edu.cn}}\\
$^{1}$School of Physics and Optoelectronic Engineering, Foshan University, Foshan, 528225, China}
\date{\today}
\maketitle

\begin{abstract}
We study the dynamics of scattering and bound magnons in a non-Hermitian spin-$1/2$ XXZ chain with complex longitudinal interactions. We find that a positive imaginary part of the interaction favors bound configurations, while a negative imaginary part favors scattering states. Numerical evolution shows that initially separated magnons contract into a compact cluster, whereas an initially contiguous cluster spreads as scattering components become dominant. This selection also occurs for four magnons and a finite N\'eel domain. In the strong-interaction limit, we obtain an effective Hamiltonian to describe the correlated propagation of adjacent magnon pairs. Moreover, under a longitudinal magnetic-field gradient, individual magnons and tightly bound pairs have different characteristic Bloch periods, and their changing relative weights produce a crossover between broad breathing patterns and compact pair motion. 
\end{abstract}

\textbf{Keywords:} non-Hermitian spin chain, magnon bound states, dynamical transitions, Bloch oscillations

\textbf{PACS:} 75.10.Pq, 75.10.Jm, 75.40.Gb

\section{Introduction}
\label{sec:introduction}

Interactions play a central role in shaping both the equilibrium phases and the post-quench dynamics of strongly correlated systems, as exemplified by the Hubbard model and the spin-\(1/2\) XXZ chain\ucite{Greiner2002MottTransition,Winkler2006RepulsivelyBound,Moeckel2008HubbardQuench,Eckstein2009Thermalization,Barmettler2009Relaxation,Collura2015XXZQuench,Ilievski2015CompleteGGE,Qin2022HubbardComputational,Arovas2022Hubbard,Xie2023IonicHubbardQuench,Zhang2024TwoDoublonBloch,Cheng2025IonicHubbardImpactIonization}. In Hubbard systems, interactions give rise to Mott phases and affect thermalization after an interaction quench\ucite{Arovas2022Hubbard,Greiner2002MottTransition,Eckstein2009Thermalization}. In the XXZ chain, exchange anisotropy affects the relaxation of antiferromagnetic order, and conserved charges constrain the post-quench stationary state\ucite{Barmettler2009Relaxation,Ilievski2015CompleteGGE}. Local-quench experiments on a Heisenberg chain realized in an optical lattice directly resolved the propagation of bound magnon pairs\ucite{Ganahl2012ComplexBoundStates,Fukuhara2013MagnonBoundStates}. Magnon bound states have also been characterized through their spatial confinement and entanglement\ucite{Dong2022MagnonConfinement}, and repulsively bound two- and three-magnon states have been identified both theoretically and experimentally\ucite{Halati2023RepulsivelyBoundMagnons,Wang2024RepulsivelyBoundMagnons}. When a lattice is tilted, a bound group of particles exhibits Bloch oscillations with a shorter period than a single particle\ucite{Khomeriki2010FractionalBloch,Corrielli2013FractionalBloch,Liu2019MultimagnonBloch,Zhang2024TwoDoublonBloch}. Related phenomena  also occur in systems with long-range interactions. In Rydberg spin chains, for example, spin clusters undergo Bloch oscillations under facilitation and remain confined near a drive resonance\ucite{Magoni2021EmergentBloch,Xiong2025ResonantRydberg}. Experiments in a synthetic Rydberg lattice have also observed correlated pair motion\ucite{Chen2024SyntheticRydberg}. In fact, bound states produce distinct excitation branches and drive ordering through condensation, and quantum quenches may probe how interaction-induced bound states modify particle and spin transport in strongly correlated systems.

Quantum systems with non-Hermitian interactions have attracted growing interest in recent years\ucite{Li2018KitaevImbalancedPairing,Yamamoto2019NonHermitianSuperfluidity,Zhang2020DynamicMagnetization,Zhang2020DissipativeIsingDegeneracy,Dora2020PTLuttingerQuench,Zhang2021IsingNonzeroTemperatures,Nakagawa2021DissipativeHubbard,Shi2023KitaevFixedLines,Wang2023NonHermitianHaldaneHubbard,Zhang2024MagneticBlochIsing,Fu2025NonHermitianMagnonTopology,Sun2025ExceptionalRings,Zhang2025NonHermitianSupersonic,Yan2026SpinNematicGamma}. This raises the question of how non-Hermiticity affects the propagation of bound states after a quench. In non-Hermitian Hubbard models, nonreciprocal hopping can change the localization of bound pairs and cause them to dissociate\ucite{Longhi2023DoublonDissociation,Wang2026NonHermitianBoundStates}. It is shown that non-Hermitian terms also change how excitations contribute as the state evolves. For example, inelastic interactions reverse magnetic correlations in dissipative Hubbard models, and site-dependent losses modify the breathing of a wave packet in tilted Bose-Hubbard chains\ucite{Nakagawa2020MagneticSignReversal,Longstaff2020BlochLosses}. In XXZ chains, complex anisotropy affects critical correlations, and nonlocal dissipation gives free magnons and bound pairs different decay rates\ucite{Yamamoto2022DissipativeXXZ,Parmee2019DissipativeMagnons}. It is thus worth investigating whether tuning a complex interaction drives a dynamical transition between many-body bound and scattering states.

In this work, we study how a complex longitudinal interaction drives transitions between scattering and bound magnon dynamics in the spin-$1/2$ XXZ chain. We take the longitudinal exchange to be $V=V_0+\ii\gamma$ and keep the transverse exchange real and reciprocal. At first glance, at fixed magnon number, the imaginary interaction in the bulk distinguishes configurations by the number of bonds occupied by two magnons. Eigenstates with different nearest-neighbor correlations thus have different imaginary energies. Changing the sign of $\gamma$ reverses the ordering of their growth rates and thus changes which components dominate the normalized state. For a single bound cluster of $n$ magnons in the bulk, we derive its dispersion and compare its growth rate with that of $n$ fully unbound magnons. Positive $\gamma$ favors the cluster, while negative $\gamma$ favors the scattering continuum. As a result, in time evolution on open chains, initially separated magnons spread before forming a compact pair for positive $\gamma$. For negative $\gamma$, an initially adjacent pair spreads as scattering components grow. Compact clusters also form in simulations with four magnons and with a finite N\'eel domain. At strong coupling, we derive an effective Hamiltonian for the motion of an adjacent pair. It gives the characteristic Bloch period of a bound pair in a longitudinal magnetic-field gradient. The full dynamics shows a crossover from spatially extended Bloch oscillations to compact pair motion, with a longer transient when the magnons start farther apart.

The rest of this paper is organized as follows: In Sec. \ref{sec:model_solutions}, we introduce the Hamiltonian of spin-$1/2$ XXZ chain with complex longitudinal interaction and present the solution of magnon states. In Sec. \ref{sec:dynamical_transitions},  we investigate the dynamical transitions between scattering and bound states of magnons through the time evolutions of magnetization and mean separation between magnons.  In Sec. \ref{sec:Bloch_oscillations}, we present the numerical results of Bloch oscillations with scattering-bound transition in the system with a longitudinal magnetic-field gradient.  Finally, we discuss and conclude our findings in Sec. \ref{sec:summary}.

\section{Model and magnon states}
\label{sec:model_solutions}

We consider a non-Hermitian spin-$1/2$ XXZ chain with open boundaries,
\begin{equation}
\hat H=J\sum_{j=1}^{L-1}
(\hat S_j^x\hat S_{j+1}^x+\hat S_j^y\hat S_{j+1}^y)
+(V_0+\ii\gamma)\sum_{j=1}^{L-1}\hat S_j^z\hat S_{j+1}^z,
\label{eq:nonhermitian_xxz}
\end{equation}
where $V_0+\ii\gamma$ is the complex nearest-neighbor longitudinal interaction with real $V_0$ and $\gamma$, and $J$ is the nearest-neighbor spin-exchange coupling. Here $L$ is the number of sites and $\hat S_j^\alpha$ ($\alpha=x,y,z$) are spin operators, with $\hat S_j^\pm=\hat S_j^x\pm\ii\hat S_j^y$. The transverse exchange $J$ produces nearest-neighbor magnon hopping with amplitude $J/2$, whereas $V_0$ and $\gamma$ specify the Hermitian and anti-Hermitian parts of the longitudinal interaction, respectively. The total magnetization is conserved, allowing each sector with a fixed magnon number to be treated independently. We choose the fully polarized state $|\Downarrow\rangle$ as the reference vacuum and define a magnon as a spin flip created by $\hat S_j^+$. Throughout this paper, $\hbar$ and the lattice spacing are set to unity, $J\ne0$, and energies $\varepsilon=E-E_{\Downarrow}$ are measured relative to $E_{\Downarrow}=(L-1)(V_0+\ii\gamma)/4$.

For real interactions, the XXZ chain supports both scattering states
and bound magnon complexes. In the latter, the magnons remain localized
relative to one another while their collective coordinate can propagate.
With the present convention, $V_0<0$ favors adjacent magnons and produces
attractive bound states, whereas sufficiently strong $V_0>0$ supports
repulsively bound states above the scattering continuum. Binding is
therefore characterized by localization in relative coordinates, rather
than solely by a low eigenenergy. Our interest is how a complex
interaction modifies this localization and the competition between
bound and scattering components during time evolution. In particular,
the imaginary parts of their eigenenergies determine their relative
amplification or attenuation. We use the coordinate Bethe ansatz\ucite{Bethe1931BetheAnsatz,Orbach1958XXZ,Yang1966BetheHypothesis,Alcaraz1987OpenXXZ,Alba2013OpenXXZ}
to compare the growth rates of bound and scattering magnons.

\subsection{Bethe ansatz solution of \texorpdfstring{$n$}{n}-magnon states}
On an infinite chain, a bound cluster of $n\ge2$ magnons forms a
Bethe string with real total momentum $K$. Its dispersion is
\begin{equation}
 \varepsilon_n^{\mathrm{str}}(K)
 =-V+J\frac{U_{n-2}(\Delta)+\cos K}{U_{n-1}(\Delta)},
 \label{eq:string_dispersion}
\end{equation}
where $V=V_0+\ii\gamma$, $\Delta=V/J$, and $U_m$ is the Chebyshev
polynomial of the second kind. Equation~\eqref{eq:string_dispersion}
applies for $U_{n-1}(\Delta)\ne0$.

For magnons ordered from left to right, shifting magnons $b+1$
through $n$ one site to the right multiplies the wave function by
$w_b$ [Eq.~\eqref{eq:gap_factors}]. Binding requires $|w_b|<1$ for
every internal gap. The growth rate of the cluster relative to the
fully unbound continuum at fixed $n$ is
\begin{equation}
 \operatorname{Im}\bigl[\varepsilon_n^{\mathrm{str}}(K)
 -\varepsilon_n^{\mathrm{sc}}\bigr]
 =\gamma\sum_{b=1}^{n-1}(1-|w_b|^2).
 \label{eq:n_imaginary_energy_selection}
\end{equation}
Positive $\gamma$ favors the bound cluster, whereas negative $\gamma$
favors the scattering continuum. This bulk comparison excludes
partially bound states and boundary modes. See Appendix~\ref{app:bethe}
for the derivation, the open-chain Bethe equations, and the
treatment of singular cases.

\subsection{Two-magnon states}
For $n=2$ and $V\ne0$, the single gap factor is
$w_1=e^{\ii K/2}J\cos(K/2)/V$. Factoring out the center-of-mass
plane wave, we write $\psi_K(j,k)=e^{\ii K(j+k)/2}\phi_K(r)$,
where $r=k-j\ge1$. The normalized relative wave function is
\begin{equation}
\phi_{K,\mathrm b}(r)=\sqrt{1-|\lambda_K|^2}\,
\lambda_K^{r-1},\quad
\lambda_K=\frac{t_K}{V_0+\ii\gamma}.
\label{eq:two_magnon_bound_wavefunction}
\end{equation}
Equation~\eqref{eq:string_dispersion} then reduces to
\begin{equation}
\varepsilon_{\mathrm b}(K)=-(V_0+\ii\gamma)+\frac{t_K^2}{V_0+\ii\gamma},\quad
 t_K=J\cos(K/2).
\label{eq:two_magnon_bound_dispersion}
\end{equation}
These expressions apply in the infinite-chain limit and the center-of-mass plane wave is normalized separately. It can be checked that a bulk bound state exists precisely when
\begin{equation}
V_0^2+\gamma^2>J^2\cos^2(K/2),
\label{eq:two_magnon_binding_region}
\end{equation}
with localization length being $\xi_K^{-1}=\ln\bigl|(V_0+\ii\gamma)/t_K\bigr|$. Thus, $|V_0+\ii\gamma|>|J|$ supports binding at every $K$, while weaker nonzero interactions bind only part of the momentum range near $K=\pi$. At $t_K=0$ the pair occupies adjacent sites exactly, while at $|V_0+\ii\gamma|=|t_K|\ne0$ its localization length diverges. The special point $V_0=\gamma=t_K=0$ has degenerate relative configurations rather than an isolated interaction-induced bound branch.

The bulk scattering continuum at fixed $K$ is parameterized by a real
relative momentum $q$,
\begin{equation}
\varepsilon_{\mathrm{sc}}(K,q)=-2(V_0+\ii\gamma)+2t_K\cos q.
\label{eq:two_magnon_scattering_energy}
\end{equation}
Defining $D=V_0^2+\gamma^2$, the two branches satisfy
\begin{align}
\operatorname{Re}\varepsilon_{\mathrm b}
 &=-V_0+\frac{t_K^2V_0}{D},\nonumber\\
\operatorname{Im}\varepsilon_{\mathrm b}
 &=-\gamma\left(1+\frac{t_K^2}{D}\right),
\label{eq:two_magnon_complex_energies}
\end{align}
and
\begin{align}
\operatorname{Re}\varepsilon_{\mathrm{sc}}
 &=-2V_0+2t_K\cos q,\nonumber\\
\operatorname{Im}\varepsilon_{\mathrm{sc}}&=-2\gamma.
\end{align}
For $\gamma=0$, the bound branch lies above the continuum for $V_0>0$ and below it for $V_0<0$, whenever the binding condition is satisfied. For complex interactions, the real projections of the branches can overlap even though their eigenenergies remain separated in the complex plane. In particular, for $V_0=0$ the bound energy is purely imaginary and its real part lies within the real projection of the scattering continuum. Spatial normalizability, rather than separation of real energies, therefore provides the appropriate binding criterion. The common vacuum contribution to the absolute energies has no effect on these comparisons or on normalized dynamics.

Since $|w_1|^2=t_K^2/D$, the general growth-rate difference
in Eq.~\eqref{eq:n_imaginary_energy_selection} reduces to
\begin{equation}
\operatorname{Im}\varepsilon_{\mathrm b}(K)
-\operatorname{Im}\varepsilon_{\mathrm{sc}}(K,q)
=\gamma\left(1-\frac{t_K^2}{D}\right).
\label{eq:imaginary_energy_selection}
\end{equation}
The factor in parentheses is positive, so the sign of $\gamma$ selects the relatively amplified sector. Under evolution by $e^{-\ii\hat Ht}$, a bound component grows relative to a scattering component for $\gamma>0$, whereas scattering is favored for $\gamma<0$. After normalization, this spectral selection can drive a redistribution between spatially compact and extended magnon configurations, provided the initial state overlaps both sectors. Changing $\gamma$ to $-\gamma$ leaves the binding domain and real dispersions unchanged while reversing this preference.

\section{Dynamical transitions}
\label{sec:dynamical_transitions}

\begin{figure}[!htbp]
\centering
\includegraphics[width=14.9cm]{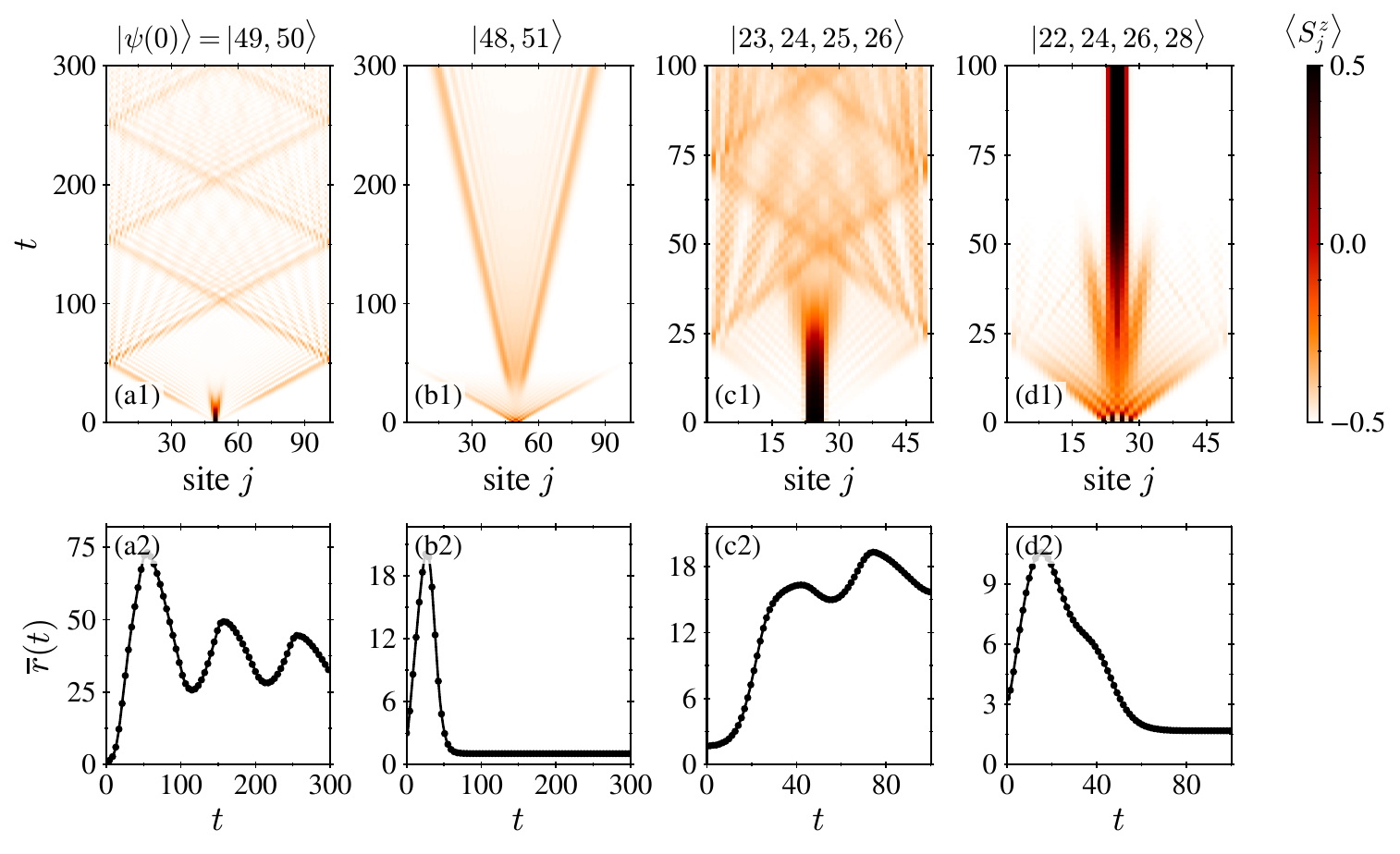}
\caption{Field-free dynamical selection of scattering and clustered magnon configurations. The upper panels (a1)--(d1) show the normalized
local magnetization $m_j(t)$; the lower panels (a2)--(d2) show the
corresponding mean pair separation $\overline r_n(t)$ defined in
Eq.~\eqref{eq:many_magnon_mean_separation}. Columns (a) and (b) contain
two magnons in an $L=101$ chain, initialized in $|49,50\rangle$ with
$\gamma=-0.1$ and $|48,51\rangle$ with $\gamma=0.1$, respectively,
and evolved to $t=300$. Columns (c) and (d) contain four magnons in an
$L=50$ chain, initialized in $|23,24,25,26\rangle$ with $\gamma=-0.1$
and $|22,24,26,28\rangle$ with $\gamma=0.1$, respectively,
and evolved to $t=100$. All panels use open boundaries, $J=1$,
$V_0=4$. RK4 evolution uses $\Delta t=0.002$ with normalization after
each step. Energies and times are expressed in units of $J$ and
$J^{-1}$, respectively.}
\label{fig:field_free_transitions}
\end{figure}

The imaginary interaction offers direct control over the dynamical competition between bound and scattering states. To examine this mechanism, we consider the field-free evolution generated by the Hamiltonian in Eq.~\eqref{eq:nonhermitian_xxz},
\begin{equation}
|\psi(t)\rangle=e^{-\ii\hat Ht}|\psi(0)\rangle.
\label{eq:nonhermitian_time_evolution}
\end{equation}
Since the evolution is nonunitary, observables are evaluated using normalized right-state expectation values,
\begin{equation}
\rr{\hat{O}}_t=
\frac{\langle\psi(t)|\hat O|\psi(t)\rangle}
{\langle\psi(t)|\psi(t)\rangle}.
\label{eq:normalized_right_expectation}
\end{equation}
For a diagonalizable Hamiltonian, the spectral expansion reads $|\psi(t)\rangle=\sum_\alpha a_\alpha e^{-\ii E_\alpha t}|R_\alpha\rangle$, where $\hat H|R_\alpha\rangle=E_\alpha|R_\alpha\rangle$ and $a_\alpha$ is fixed by the initial state through the dual left eigenvectors. Components with larger $\operatorname{Im}E_\alpha$ are relatively amplified. Equation~\eqref{eq:imaginary_energy_selection} therefore predicts preferential selection of bulk bound components for $\gamma>0$ and scattering components for $\gamma<0$. Here a dynamical transition denotes the resulting change in the dominant spatial character of the normalized state. For a time-independent Hamiltonian, this selection follows from unequal amplification of initially occupied eigenmodes. In a finite open chain, its manifestation also depends on boundary modes and initial spectral weights.

We initialize two spin flips at sites $j_0$ and $k_0$ with $j_0<k_0$, 
\begin{equation}
|\psi(0)\rangle=\hat S_{j_0}^+\hat S_{k_0}^+|\Downarrow\rangle,
\label{eq:two_magnon_initial_state}
\end{equation}
and denote their initial separation by $r_0=k_0-j_0$. This localized configuration generally overlaps both bound and scattering states, allowing their dynamical competition to be probed without preparing individual eigenmodes. Adjacent spin flips provide a substantial bound-state contribution, whereas increasing $r_0$ suppresses overlap with tightly bound pairs. We expand the evolving state in the two-magnon basis,
\begin{equation}
|\psi(t)\rangle=\sum_{1\le j<k\le L}c_{jk}(t)\hat S_j^+\hat S_k^+|\Downarrow\rangle,
\label{eq:two_magnon_expansion}
\end{equation}
and integrate the Schr\"odinger equation using the fourth-order Runge-Kutta (RK4) method and the state is normalized after each complete time step\ucite{Zhang2024MagneticBlochIsing,Mahoney2024NonHermitianTransport,Senoo2026AtomArray}. This procedure removes the overall change in norm while retaining the relative amplification that controls the observables. The corresponding configuration probabilities are
\begin{equation}
P_{jk}(t)=\frac{|c_{jk}(t)|^2}{\sum_{a<b}|c_{ab}(t)|^2}.
\label{eq:normalized_pair_probability}
\end{equation}
The magnetization and mean separation can be calculated from these
probabilities.

We characterize the dynamics through the local longitudinal
magnetization and mean magnon separation.
With $\hat n_j=\hat S_j^z+1/2$, the magnetization is
\begin{equation}
m_j(t)=\rr{\hat S_j^z}_t
=-\frac12+\sum_{k<j}P_{kj}(t)+\sum_{k>j}P_{jk}(t).
\label{eq:local_magnetization}
\end{equation}
Its spatial profile resolves magnon propagation, while
$\sum_j[m_j(t)+1/2]=2$ expresses the fixed magnon number.
For $j<k$, the density correlation satisfies
$\rr{\hat n_j\hat n_k}_t=P_{jk}(t)$, giving the mean separation\ucite{Halati2023RepulsivelyBoundMagnons}
\begin{equation}
\overline r(t)=\sum_{j<k}(k-j)\rr{\hat n_j\hat n_k}_t.
\label{eq:mean_magnon_separation}
\end{equation}

In the strong-interaction regime $|V_0+\ii\gamma|\gg|J|$, the dynamics of a bulk bound pair can be described within the adjacent-magnon subspace, which is spanned by $|b_j\rangle=\hat S_j^+\hat S_{j+1}^+|\Downarrow\rangle$. Second-order perturbation theory gives the effective Hamiltonian, measured relative to the polarized vacuum,
\begin{equation}
\begin{aligned}
\hat H_{\mathrm b}^{\mathrm{eff}}
={}&\epsilon_{\mathrm b}\sum_j|b_j\rangle\langle b_j|\\
&+J_{\mathrm b}\sum_j\bigl(|b_{j+1}\rangle\langle b_j|
+|b_j\rangle\langle b_{j+1}|\bigr),
\end{aligned}
\label{eq:effective_bound_pair_hamiltonian}
\end{equation}
where the strengths of effective onsite potential and hopping are
\begin{equation}
\epsilon_{\mathrm b}=-(V_0+\ii\gamma)+\frac{J^2}{2(V_0+\ii\gamma)},\quad
J_{\mathrm b}=\frac{J^2}{4(V_0+\ii\gamma)}.
\end{equation}
Pair translation proceeds through a virtual configuration with separated magnons, giving a hopping scale of order $J^2/|V_0+\ii\gamma|$. Both $\epsilon_{\mathrm b}$ and $J_{\mathrm b}$ are generally complex. The forward and backward hopping amplitudes are equal, rather than complex conjugates, as required by the reciprocal non-Hermitian microscopic Hamiltonian. The effective dispersion,
\begin{equation}
	\epsilon_{\mathrm b}+2J_{\mathrm b}\cos K=-(V_0+\ii\gamma)+\frac{J^2\cos^2(K/2)}{V_0+\ii\gamma},
\end{equation}
reproduces the bulk bound branch in Eq.~\eqref{eq:two_magnon_bound_dispersion}. Once bound components dominate, this description accounts for correlated pair propagation with a compact relative distribution and a slower spatial expansion than that of individual magnons. It describes motion within the bound sector and  the preceding competition with scattering components requires the full two-magnon evolution. In particular, the overall complex energy shift cancels upon normalization, whereas the complex hopping can still reshape the pair distribution through momentum-dependent amplification.

\begin{figure}[!b]
\centering
\includegraphics[width=14.9cm]{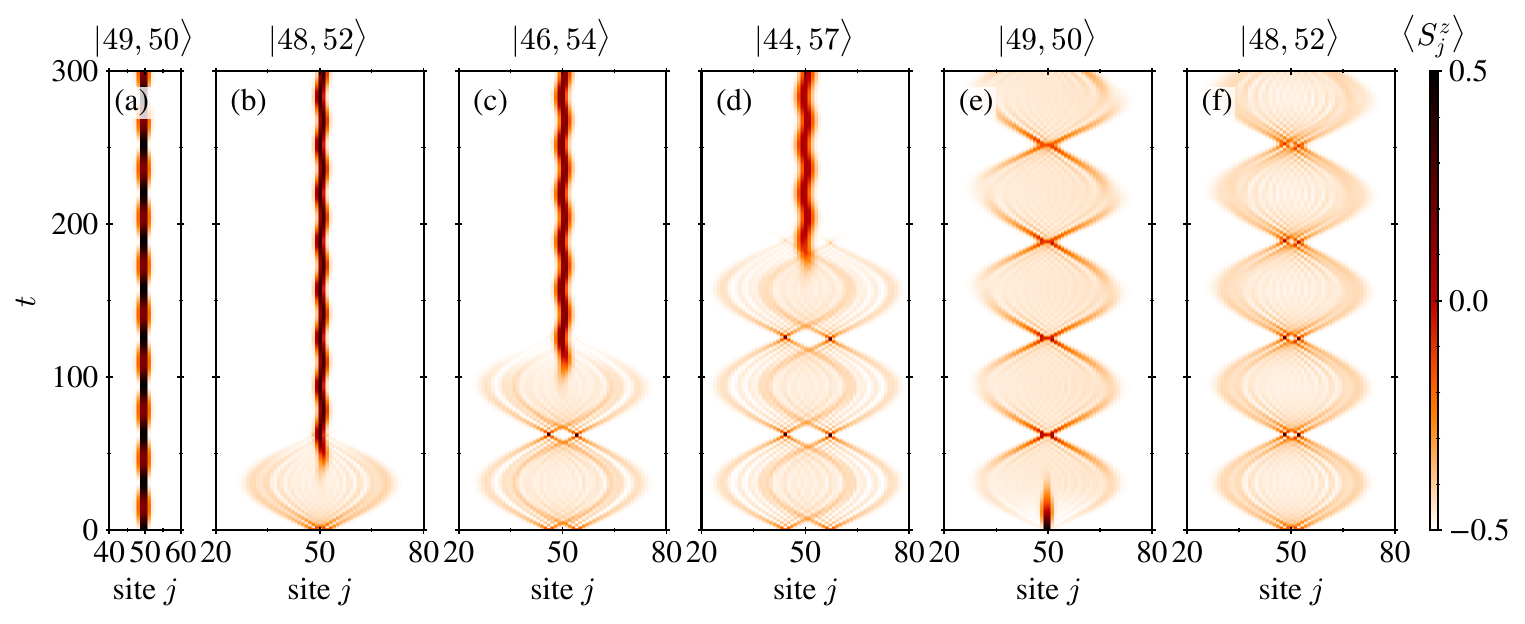}
\caption{Two-magnon Bloch oscillations and the crossover from extended to compact motion. Color maps show the normalized magnetization $m_j(t)$ for an open chain with $L=101$, $J=1$, $V_0=4$, and $F=0.1$. Panels (a)--(d) use $\gamma=0.1$ and initial states $|49,50\rangle$, $|48,52\rangle$, $|46,54\rangle$, and $|44,57\rangle$, respectively. Panels (e) and (f) use $\gamma=-0.1$ and initial states $|49,50\rangle$ and $|48,52\rangle$, respectively. The displayed site ranges are $40\le j\le60$ in (a) and $20\le j\le80$ in (b)--(f); the full chain is used in every evolution. The RK4 step is $\Delta t=0.002$, and the state is normalized after each step. Time runs from $0$ to $300$ in units of $J^{-1}$. The individual-magnon and tightly bound-pair Bloch periods are $T_{\mathrm B}=2\pi/|F|\simeq62.8$ and $T_{\mathrm B}^{(\mathrm b)}=\pi/|F|\simeq31.4$, respectively.}
\label{fig:two_magnon_bloch}
\end{figure}

For the many-magnon comparisons below, we initialize product states $|j_1,\ldots,j_n\rangle=\prod_{a=1}^n\hat S_{j_a}^+|\Downarrow\rangle$ and evaluate the magnetization in the fixed-$n$ sector using the same normalized right-state prescription. The mean separation is generalized to the average over all unordered magnon pairs,
\begin{equation}
\overline r_n(t)=\frac{2}{n(n-1)}\sum_{j<k}(k-j)
\rr{\hat n_j\hat n_k}_t.
\label{eq:many_magnon_mean_separation}
\end{equation}
It reduces to Eq.~\eqref{eq:mean_magnon_separation} for $n=2$; we retain the notation $\overline r$ in the figures. A product state occupying $n$ consecutive sites has $\overline r_n=(n+1)/3$, providing a reference for a compact cluster.

Figure~\ref{fig:field_free_transitions} illustrates the effect of the sign of $\gamma$ on initially compact and separated configurations. The results in Figs.~\ref{fig:field_free_transitions}(a) and (b) indicate that for two adjacent magnons with $\gamma=-0.1$, the initial localized magnetization broadens and the mean separation increases strongly, indicating the growing importance of scattering components. Later oscillations of $\overline r$ accompany reflections from the open boundaries and should be distinguished from the field-induced Bloch oscillations considered below. For $\gamma=0.1$, the initially separated pair first expands, but subsequently selects a compact relative distribution: $\overline r$ decreases to approximately $1.0$ after $t=100$, consistent with bound-pair selection. Its magnetization can nevertheless spread through collective pair motion. In Figs.~\ref{fig:field_free_transitions}(c) and (d), the four-magnon results show a similar distinction. Negative $\gamma$ destabilizes the initially contiguous block, whereas positive $\gamma$ selects a compact distribution after an initial expansion. In the latter case, $\overline r_4(100)\simeq1.68$, close to the contiguous-block value $5/3$. These observations support the spectral-selection mechanism beyond the two-magnon sector. The broad transient before contraction also shows that the selected spatial structure need not resemble the initial configuration.

\section{Bloch oscillations with scattering-bound transition}
\label{sec:Bloch_oscillations}

Bloch oscillations provide a dynamical probe of the competition between scattering and bound magnons, because these excitations respond differently to a spatially uniform force. An individual magnon has the characteristic Bloch angular frequency $\omega_{\mathrm B}=|F|$, whereas a tightly bound pair experiences twice the force under translation by one lattice site. In the regime where dissociation is negligible, its characteristic frequency is therefore $\omega_{\mathrm B}^{(\mathrm b)}=2|F|$, corresponding to half the single-magnon period. These scales suggest that non-Hermitian selection of the dominant sector can change the principal oscillation pattern without changing the applied field gradient. For an initially localized configuration, the response can appear as periodic expansion and contraction of the spatial distribution; an oscillating center of mass is not required. Coexisting bound and scattering components can instead produce a superposition of the two characteristic temporal responses, whose relative prominence evolves under unequal amplification. Complex interactions may also modify the oscillation envelope and spatial extent. We therefore examine the magnetization and mean separation to distinguish pair breathing from relative spreading. Frequency doubling is an expectation for a well isolated bound-pair sector, while the detailed response near the scattering-bound crossover must be determined from the full dynamics.

To investigate this response, we introduce a longitudinal magnetic-field gradient into the original Hamiltonian,
\begin{equation}
\hat{\mathcal H}=\hat H+F\sum_{j=1}^{L}j\hat S_j^z,
\label{eq:tilted_nonhermitian_xxz}
\end{equation}
where the real parameter $F$ is the Zeeman-energy difference between neighboring sites. Up to a state-independent vacuum contribution, the additional term is $F\sum_j j\hat n_j$ and produces the two-magnon potential $F(j+k)$ in the configuration basis. Translating a single magnon by one site changes this potential by $F$, whereas translating an adjacent pair changes it by $2F$. In the strong-binding, weak-gradient regime $|V_0+\ii\gamma|\gg|J|,|F|$, the leading pair description is consequently
\begin{equation}
\hat{\mathcal H}_{\mathrm b}^{\mathrm{eff}}
\simeq\hat H_{\mathrm b}^{\mathrm{eff}}
+F\sum_j(2j+1)|b_j\rangle\langle b_j|.
\label{eq:tilted_effective_bound_pair}
\end{equation}
Here gradient corrections to the virtual-hopping denominators are neglected. The resulting bulk pair ladder has spacing $2F$, while the individual-magnon scale remains $F$. We use the initial state, normalized RK4 evolution, and observables defined in Sec.~\ref{sec:dynamical_transitions}, replacing $\hat H$ by $\hat{\mathcal H}$. Varying $\gamma$ at fixed $V_0$ and $F$ then tests how interaction-induced spectral selection competes with field-induced localization. The zero-field preference inferred from Eq.~\eqref{eq:imaginary_energy_selection} supplies a reference; finite-gradient resonances, pair dissociation, and boundary effects can modify it outside the isolated-pair regime.

The magnetization maps in Fig.~\ref{fig:two_magnon_bloch} resolve the competition between these two characteristic responses. For positive $\gamma$, the adjacent initial pair in panel (a) remains spatially compact and exhibits repeated breathing on the bound-pair time scale. Increasing the initial separation in panels (b)--(d) produces an extended oscillatory transient before a narrow, slowly varying pattern emerges. The transient persists longer for more widely separated magnons, consistent with their smaller initial overlap with the bound sector. In particular, panel (d) retains several broad oscillation cycles before contraction. The initial broad response has a period close to $T_{\mathrm B}\simeq62.8$, whereas the isolated-pair prediction is $T_{\mathrm B}/2$. For negative $\gamma$, panels (e) and (f) retain broad breathing patterns rather than selecting a compact pair, even when the initial magnons are adjacent. Their late-time mean-separation maxima recur at intervals of approximately $62.8$, consistent with the individual-magnon Bloch scale. Thus, changing $\gamma$ and the initial separation controls both the relative visibility of scattering and bound motion and the duration of the crossover. A narrow late-time magnetization profile alone does not establish frequency doubling; resolving the pair period requires temporal recurrences within the selected sector.

\begin{figure}[!htbp]
\centering
\includegraphics[width=7.4cm]{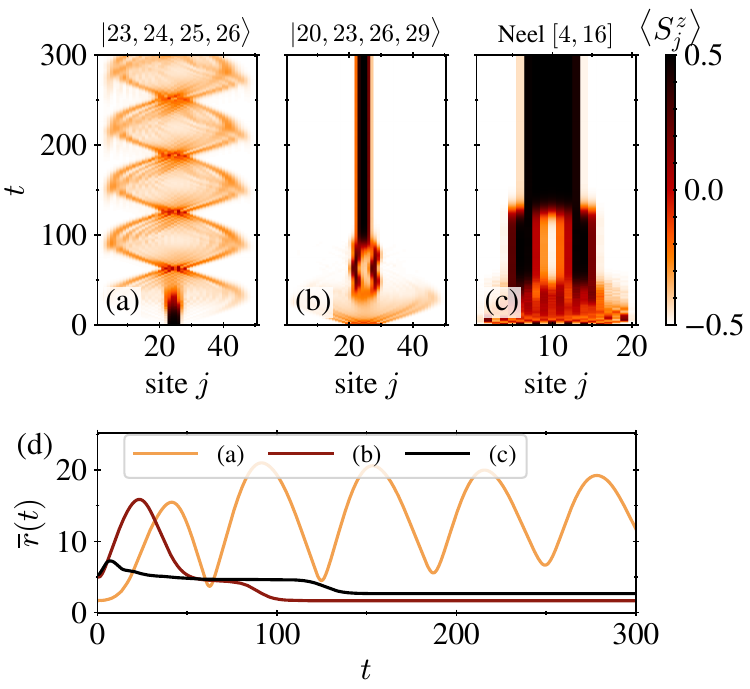}
\caption{Field-driven dynamics beyond two magnons. Panels (a)-(c) show $m_j(t)$; panel (d) compares the mean pair separations $\overline r_n(t)$, with orange, red, and black curves corresponding to (a), (b), and (c), respectively. Panel (a):
$n=4$, $L=50$, $\gamma=-0.1$, and initial state $|23,24,25,26\rangle$. Panel (b): $n=4$, $L=50$, $\gamma=0.1$,
and initial state $|20,23,26,29\rangle$. Panel (c): $L=20$,
$\gamma=0.1$, and a finite N\'eel domain on sites $4$-$16$, with
up spins at $4,6,8,10,12,14,16$ ($n=7$) and all other spins down.
Common parameters are $J=1$, $V_0=4$, $F=0.1$, and open boundaries. Evolution extends to $t=300$
in units of $J^{-1}$, with RK4 step $\Delta t=0.002$ and normalization
after every step.}
\label{fig:many_magnon_bloch}
\end{figure}

Figure~\ref{fig:many_magnon_bloch} extends this comparison to four magnons and a finite N\'eel domain. For the four-magnon block with $\gamma=-0.1$, the initial compact profile gives way to broad, repeated expansion and contraction, accompanied by pronounced oscillations of $\overline r_4$. Its late-time cycles remain close to the individual-magnon Bloch period. With $\gamma=0.1$, the initially separated four magnons instead undergo a transient expansion followed by contraction into a nearly stationary compact profile, with $\overline r_4(300)\simeq1.68$. The seven-magnon N\'eel domain also loses its initial alternating structure and develops a dense central region. Its mean separation approaches $\overline r_7(300)\simeq2.68$, close to the contiguous seven-site value $8/3$. Because $\overline r_n$ is averaged over pairs, these limiting values can be compared across particle numbers without the trivial factor $\binom n2$. The results are consistent with the selection of compact many-magnon configurations by positive $\gamma$ even in the tilted chain. They do not, by themselves, demonstrate coherent oscillations of a rigid $n$-magnon cluster: such motion becomes increasingly slow at strong coupling, while the plotted time window is dominated by formation and localization of the dense region.

\section{Summary}
\label{sec:summary}

In summary, our results show that tuning the imaginary part of the longitudinal exchange shifts the balance between bound and scattering magnons and thereby controls the dominant Bloch oscillation pattern in the XXZ chain. We demonstrate that changing the sign of the imaginary longitudinal exchange in the spin-$1/2$ XXZ chain reverses the relative amplification of bound and scattering magnons. The coordinate Bethe ansatz gives the bulk dispersion of an $n$-magnon bound cluster and its growth rate relative to the fully unbound continuum. For two magnons, the binding condition is even in $\gamma$. In the normalized dynamics on open chains, initially separated magnons  form a compact pair for $\gamma>0$, and an initially adjacent pair  spreads for $\gamma<0$. We also find compact clusters for positive $\gamma$ in simulations of four magnons and a finite N\'eel domain. At strong coupling, the effective Hamiltonian describes the motion of an adjacent pair in a longitudinal field gradient and gives a Bloch period half that of an individual magnon. For positive $\gamma$, the simulations show broad Bloch oscillations before the pair becomes compact. These oscillations persist longer when the magnons start farther apart. The imaginary exchange can thus change the dominant magnon correlations at fixed real exchange and field gradient. Tracking the magnetization and spin correlations in time could test this selection and show whether larger clusters undergo Bloch oscillations after they form.

\appendix
\refstepcounter{section}
\setcounter{equation}{0}
\renewcommand{\theequation}{\thesection\arabic{equation}}
\renewcommand{\theHequation}{appendix.\thesection.\arabic{equation}}
\section*{Appendix \thesection: Coordinate Bethe ansatz and bound magnon clusters}
\label{app:bethe}
\addcontentsline{toc}{section}{Appendix \thesection: Coordinate Bethe ansatz and bound magnon clusters}

\subsection{Quantization on the open chain}

An $n$-magnon eigenstate is written as
\begin{equation}
|\Psi_n\rangle=\sum_{1\le x_1<\cdots<x_n\le L}
\psi(\bm x)\prod_{a=1}^n\hat S_{x_a}^+|\Downarrow\rangle,
\end{equation}
with the open-chain coordinate Bethe ansatz
\begin{equation}
\psi(\bm x)=\sum_{P\in\mathcal S_n}\sum_{\bm\sigma\in\{\pm1\}^n}
 A(P,\bm\sigma)\exp\!\left(\ii\sum_{a=1}^n
 \sigma_a k_{P_a}x_a\right).
\label{eq:coordinate_bethe_ansatz}
\end{equation}
Here $P\in\mathcal S_n$ permutes the quasimomenta, and the signs
$\sigma_a$ account for reflections at the chain ends. We write
$V=V_0+\ii\gamma$, $\Delta=V/J$, and $z_a=e^{\ii\sigma_a k_{P_a}}$.
At adjacent sites, the plane-wave extension of $\psi$ must satisfy
\begin{equation}
 \psi(x,x)+\psi(x+1,x+1)=2\Delta\psi(x,x+1),
 \label{eq:bethe_contact}
\end{equation}
with spectator coordinates suppressed. This replaces the two
forbidden hops by the contact energy $V$. The exchange amplitude
$S(z_a,z_b)$ is the ratio
\begin{equation}
\frac{A(\ldots,z_b,z_a,\ldots)}{A(\ldots,z_a,z_b,\ldots)}
=-\frac{1+z_a z_b-2\Delta z_b}{1+z_a z_b-2\Delta z_a}.
\label{eq:bethe_scattering}
\end{equation}
Each end site has only one neighbor. The corresponding boundary
conditions $\psi(0,\ldots)=\Delta\psi(1,\ldots)$ and
$\psi(\ldots,L+1)=\Delta\psi(\ldots,L)$ give
\begin{align}
\frac{A(z^{-1},\ldots)}{A(z,\ldots)}
 &=-\frac{1-\Delta z}{1-\Delta/z},\nonumber\\
\frac{A(\ldots,z^{-1})}{A(\ldots,z)}
 &=-z^{2L}\frac{z-\Delta}{z^{-1}-\Delta}.
\label{eq:bethe_reflections}
\end{align}
Let $u_a=e^{\ii k_a}$ denote the unreflected roots. Moving $u_a$
from the left end to the right end and back, with one reflection
at each end, must restore the original amplitude. Equations~\eqref{eq:bethe_scattering}
and~\eqref{eq:bethe_reflections} thus give the open-chain Bethe
equations\ucite{Alba2013OpenXXZ}
\begin{equation}
 u_a^{2L}\left(\frac{u_a-\Delta}{1-\Delta u_a}\right)^2
 \prod_{b\ne a}S(u_a,u_b)S(u_a,u_b^{-1})=1,
 \label{eq:open_quantization}
\end{equation}
for $a=1,\ldots,n$. The corresponding energy is
\begin{equation}
\varepsilon_n=-n(V_0+\ii\gamma)+J\sum_{a=1}^n\cos k_a.
\label{eq:n_magnon_energy}
\end{equation}
These relations extend to complex $V$ and complex quasimomenta\ucite{Shibata2019DissipativeIsing,Yamamoto2022DissipativeXXZ}.
The amplitude ratios assume regular roots. Singular solutions must
yield a nonzero wave function satisfying the original difference equations.

\subsection{Bulk strings and their dispersion}

For a regular string on an infinite chain, only
$\psi\propto\prod_a z_a^{x_a}$ survives in the ordered sector.
Vanishing exchange amplitudes [Eq.~\eqref{eq:bethe_scattering}]
and decay in all relative coordinates require
\begin{equation}
\begin{gathered}
z_{a+1}=(2\Delta-z_a)^{-1},\quad
\prod_{a=1}^n z_a=e^{\ii K},\quad K\in\mathbb R,\\
\left|\prod_{a=b+1}^n z_a\right|<1,
\quad b=1,\ldots,n-1.
\end{gathered}
\label{eq:n_string_condition}
\end{equation}
With $g_b=x_{b+1}-x_b-1$ empty sites in gap $b$ and
$w_b=\prod_{a=b+1}^n z_a$, the wave function becomes
\begin{equation}
 \psi_K(\bm x)\propto e^{\ii Kx_1}\prod_{b=1}^{n-1}w_b^{g_b}.
 \label{eq:bulk_gap_wave}
\end{equation}
Since $z_a=w_{a-1}/w_a$, Eq.~\eqref{eq:n_string_condition}
reduces to the linear recurrence
\begin{equation}
 w_{b-1}+w_{b+1}=2\Delta w_b,\quad
 w_0=e^{\ii K},\quad w_n=1.
 \label{eq:gap_recurrence}
\end{equation}
This recurrence also follows directly from the two hops that
reduce a nonzero gap $g_b$ by one site. Their combined amplitude
is proportional to $J(w_{b-1}+w_{b+1})/2$, which must balance
the missing interaction term $Vw_b$.
Normalizability requires $|w_b|<1$ for all internal gaps.
The gap representation also covers $w_b=0$, for which only
$g_b=0$ contributes.

Let $U_m(\Delta)$ denote the Chebyshev polynomial of the second kind,
with $U_{-1}=0$, $U_0=1$, and $U_{m+1}=2\Delta U_m-U_{m-1}$.
Iterating Eq.~\eqref{eq:gap_recurrence} from the left gives
$w_b=U_{b-1}(\Delta)w_1-U_{b-2}(\Delta)e^{\ii K}$ for $1\le b\le n$.
Imposing $w_n=1$ for $U_{n-1}(\Delta)\ne0$ yields
\begin{equation}
 w_b=\frac{e^{\ii K}U_{n-b-1}(\Delta)+U_{b-1}(\Delta)}
 {U_{n-1}(\Delta)}.
 \label{eq:gap_factors}
\end{equation}
When all magnons occupy consecutive sites, only the two outermost
magnons can hop. Evaluating the Schr\"odinger equation on this
configuration gives
\begin{equation}
 \varepsilon_n^{\mathrm{str}}(K)
 =-V+\frac J2\bigl(e^{-\ii K}w_1+w_{n-1}\bigr).
 \label{eq:string_gap_energy}
\end{equation}
Substituting Eq.~\eqref{eq:gap_factors} for $w_1$ and $w_{n-1}$
gives Eq.~\eqref{eq:string_dispersion}. If $U_{n-1}(\Delta)=0$,
one must solve Eq.~\eqref{eq:gap_recurrence} directly, check
normalizability, and use Eq.~\eqref{eq:string_gap_energy}.

\subsection{Relative growth rates}

To compare growth rates, define $\hat n_j=\hat S_j^z+1/2$,
$\hat C=\sum_{j=1}^{L-1}\hat n_j\hat n_{j+1}$, and
$\hat B=(\hat n_1+\hat n_L)/2$. In the fixed-$n$ sector of the
open chain,
\begin{equation}
\begin{aligned}
\hat H-E_{\Downarrow}&=\frac J2\sum_{j=1}^{L-1}
(\hat S_j^+\hat S_{j+1}^-+\mathrm{H.c.})\\
&\quad +V(\hat C-n+\hat B).
\end{aligned}
\label{eq:bulk_magnon_hamiltonian}
\end{equation}
Writing $\langle\hat O\rangle_R=\langle\Psi_n|\hat O|\Psi_n\rangle/
\langle\Psi_n|\Psi_n\rangle$ for a right eigenstate and using the
Hermiticity of the hopping term, we obtain
\begin{equation}
 \operatorname{Im}\varepsilon_n
 =\gamma\bigl(-n+\langle\hat C\rangle_R+\langle\hat B\rangle_R\bigr).
 \label{eq:n_imaginary_energy}
\end{equation}
In the bulk, the end term $\hat B$ is absent. For the string in
Eq.~\eqref{eq:bulk_gap_wave}, each gap has a geometric distribution
with $\Pr(g_b=0)=1-|w_b|^2$. The mean number of occupied
nearest-neighbor bonds is therefore $\sum_{b=1}^{n-1}(1-|w_b|^2)$,
which gives
\begin{equation}
 \operatorname{Im}\varepsilon_n^{\mathrm{str}}(K)
 =-\gamma\left(1+\sum_{b=1}^{n-1}|w_b|^2\right).
 \label{eq:string_rate}
\end{equation}
For fully unbound magnons, $\langle\hat C\rangle_R\to0$ in the
thermodynamic limit at fixed $n$, so the bulk scattering continuum
has $\operatorname{Im}\varepsilon_n^{\mathrm{sc}}=-n\gamma$.
Subtracting this value from Eq.~\eqref{eq:string_rate} gives
Eq.~\eqref{eq:n_imaginary_energy_selection}. Each term in the sum
is positive within the binding domain. At strong coupling,
$|w_b|\ll1$ and the string energy approaches $-V$. In a finite
open chain, the end contribution in Eq.~\eqref{eq:n_imaginary_energy}
can change the growth rates of boundary modes\ucite{Alba2013OpenXXZ}.

\addcontentsline{toc}{chapter}{Acknowledgment}
\section*{Acknowledgment}
This work was supported by the National Natural Science Foundation of China (Grants No. 12505015), and the Guangdong Basic and Applied Basic Research Foundation (Grants No. 2024A1515110222).

\phantomsection
\addcontentsline{toc}{section}{\refname}
\bibliographystyle{cpb}
\bibliography{references}

\end{CJK*}

\end{document}